\documentclass[final,5p,times,twocolumn,margin=1in]{elsarticle}

\usepackage{amssymb}
\usepackage{lipsum}
\usepackage{array} 
\usepackage{array} 
\usepackage{booktabs} 
\usepackage{multirow} 
\usepackage{pdflscape}  
\usepackage{longtable}  
\usepackage{tabularx}   
\usepackage{rotating}
\usepackage{fancyhdr}
\usepackage{lipsum}
\usepackage{pdfpages}
\usepackage{xcolor}
\usepackage{enumitem}
\usepackage{booktabs}
\usepackage{graphicx}

\fancypagestyle{myfancylandscape}{
    \fancyhf{} 
    \fancyfoot[C]{\thepage} 
}

\journal{Results in Physics}

\setcitestyle{square}

\begin{document}

\begin{frontmatter}



\title{Towards Tiny Autonomic Computing: Challenges, Enablers, and Open Research Directions}

\author[first]{Wojciech Kalka}
\affiliation[first]{organization={AGH University},
            city={Krakow},
            country={PL}}

\author[first]{Kamil Faber}

\author[second]{Ruitao Xue}
\affiliation[second]{organization={Newcastle University},
            city={Newcastle upon Tyne},
            country={UK}}

\author[second]{Devki Nadan Jha}

\author[third]{Aleksander Slominski}
\affiliation[third]{organization={IBM TJ Watson},
            city={New York},
            country={USA}}

\author[second]{Rajiv Ranjan}

\author[second]{Tomasz Szydlo}

\begin{abstract}
%
Autonomic Computing (AC) is a foundational paradigm that addresses the growing complexity of modern computing systems by enabling autonomous, self-managing operation.
AC has traditionally focused on cloud and middleware environments, where abundant computational and energy resources enable the deployment of complex resource-heavy self-managing control loops. However, the rapid expansion of the Internet of Things exposes a critical gap at the extreme edge, where microcontroller-based devices operate under severe constraints in memory, energy, and compute. 
This paper examines the convergence of Autonomic Computing and Tiny Machine Learning (TinyML) and argues for extending autonomic principles down to resource-constrained IoT end devices.
We introduce the concept of Tiny Autonomic Computing (TinyAC) as a lightweight, decentralised realisation of the MAPE-K paradigm tailored to resource-constrained devices. We identify three crucial enablers of autonomy at the extreme edge: E1) TinyML, E2) Observability, and E3) Multi-agent coordination. Rather than proposing new algorithms, our study consolidates fragmented research and highlights fundamental gaps, particularly in benchmarking, tooling, and evaluation of closed-loop autonomy on MCUs. Moreover, we outline a research roadmap for developing scalable, resilient, and energy-aware autonomic systems across the computing continuum.
\end{abstract}


\end{frontmatter}

\section{Introduction}
\label{introduction}


{Autonomic Computing (AC) is a concept aimed at creating systems capable of self-management with minimal human intervention. Developed by IBM \cite{the_vision_of_ac} at the turn of the millennium, represents a paradigm shift in computing systems as a direct response to growing problems arising from the increasing complexity, scale, and heterogeneity of contemporary computing environments \cite{iot_vision_applications_challenges}.}
These environments have made manual administration increasingly complex, costly, and prone to error. 
The service outages can lead to substantial financial losses for businesses, and, therefore, companies often allocate a considerable proportion of IT budget to preventing and resolving system failures. Autonomic Computing offers a prospective solution to this challenge by proposing a vision for systems that are more dependable and fault-tolerant. {This is achieved through 'Self-*' capabilities, which enable systems to autonomously manage their own functioning and recover from failures.}

Since its inception, the principles of autonomic computing (AC) have become essential across a range of large-scale, computationally complex domains. Initially, the paradigm found its most significant application in enterprise environments such as data centres, grid computing, and database management systems, where autonomic managers \cite{ac_architecture_blueprint} were implemented to optimise performance and ensure high availability. Over time, AC has emerged as a critical enabler for advancement of Cloud Computing, supporting mechanisms for elastic, on-demand resource allocation \cite{practical_task_allocation_with_mapek} and the management of Quality of Service (QoS) \cite{data_driven_adaptation_in_microservices_architecture}, which are central to contemporary cloud services. As the digital landscape has advanced, the significance of AC has extended further into increasingly distributed and critical areas, such as Cyber-physical Systems (CPS)\cite{enabling_self_adaptive_for_cps} \cite{modeling_processes_for_smart_cps} and security-sensitive systems\cite{detecting_and_mitigating_jamming_attacks_in_iot} \cite{iot_data_confidentiality_self_management}\cite{towards_multilayer_strategy_againts_attacks_in_iot}\cite{autonimic_schemes_for_threat_mitigation_in_iot}, where autonomic capabilities are crucial to ensure resilience.


\subsection{Motivation}
{While Autonomic Computing has advanced considerably, its development is not yet complete. So far, research has been mainly focused on the cloud and middleware layers of the computing stack \cite{monitoring_solution_middleware_level_qos_management}\cite{need_for_adaptive_middleware}, where both computational power and energy resources are relatively abundant.} Consequently, within the emerging computing continuum that spans the cloud, edge, and IoT layers, the end-device layer has been overlooked due to its unique constraints and challenges. The motivation to apply the principles of Autonomous Computing to low-power Internet of Things (IoT) devices arises from the urgent challenges associated with the growing complexity, unreliability, and scalability issues in modern IoT ecosystems\cite{mape-k_approach_to_autonomic_microservices}\cite{iot_autonomic_network_management}. The explosive growth of IoT, characterised by its decentralised nature and resource-constrained heterogeneous devices, exposes the limitations of traditional AC models. These models, designed for resource-rich environments, struggle to address the significant constraints in processing power, memory, and energy that define IoT devices\cite{energy_aware_approach_self-adaptive_edge}. This gap underscores the need to rethink and adapt autonomic principles to align with the distinct requirements of IoT deployments. The necessity of this effort is highlighted by common failures in IoT systems caused by problems such as poor integration, unreliable connectivity\cite{review_network_protocol_design_autonomic_iot}, inadequate power management\cite{sot_energy_efficient_network_management}, limited hardware resources, inconsistent data quality\cite{monitoring_autonomic_middleware_level_qos_management_iot}, and insufficient security measures\cite{better_safe_than_never}.

Furthermore, challenges such as interoperability across diverse devices, lack of adaptive mechanisms, and inadequate lifecycle planning result in unsustainable systems that fail to scale or evolve efficiently. The conjunction of Autonomic Computing's long-standing vision of self-managing systems with these immediate challenges in the IoT domain presents an opportunity to develop lightweight, decentralised, and adaptive approaches. This direction is crucial for achieving a high level of autonomy and sustainable scalability in resource-constrained environments, making it a vital research area within the broader field of Autonomic Computing.

\subsection{Novelty and Contribution}
\begin{figure*}[ht]
    \centering
    \includegraphics[width=\textwidth]{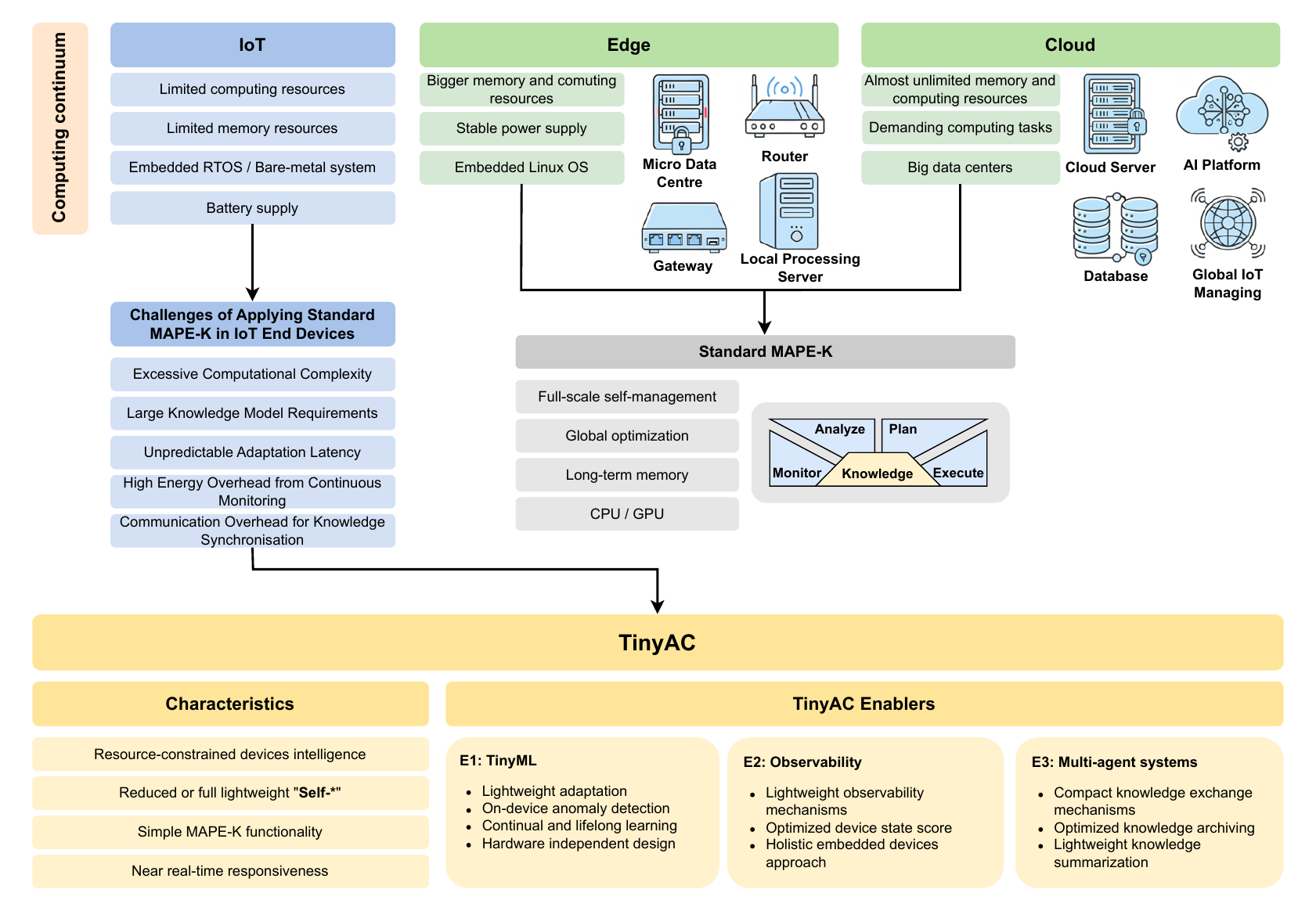}
    \caption{Positioning TinyAC Within the IoT–Edge–Cloud Computing Continuum}
    \label{fig:tinyac_idea}
\end{figure*}

This paper is positioned as a survey-driven vision and research agenda that revisits Autonomic Computing (AC) in the context of extreme-edge and microcontroller-based IoT systems (Fig.~\ref{fig:tinyac_idea}). While autonomic principles have been extensively studied in cloud and edge environments, their application at the MCU level remains largely unexplored despite the increasing intelligence embedded in end devices.

From a \textit{conceptual standpoint}, the paper introduces Tiny Autonomic Computing (TinyAC) within an Autonomic Computing Continuum spanning cloud, edge, and end devices. TinyAC promotes the decentralisation of autonomic control down to resource-constrained microcontrollers, enabling lightweight realisations of the autonomic computing principles that operate under strict memory, energy, and compute constraints.

From an \textit{integrative perspective}, this work unifies three research streams that are typically treated separately such as Autonomic Computing, Tiny Machine Learning (TinyML), and Multi-Agent Systems (MAS). TinyML provides on-device analytical capability, MAS enables decentralised coordination, and AC offers the control framework that structures adaptation and self-management across the IoT-Edge-Cloud continuum.

From a \textit{methodological perspective}, the paper identifies key gaps in current research practice, such as the lack of benchmarks, evaluation methodologies, and tooling for autonomic behaviour on MCU-based platforms. Existing TinyML benchmarks focus on isolated inference metrics, while autonomic computing evaluations target cloud and edge systems, leaving closed-loop autonomy at the extreme edge largely unmeasured.

Overall, this work contributes by consolidating fragmented literature, clarifying open challenges, and defining a research roadmap for autonomic computing at the extreme edge rather than proposing new algorithms.
Specifically, our contributions include: i) reviewing existing works on Autonomic Computing to identify the algorithms and methods used in such systems, ii) introducing and discussing the concept of the AC Continuum, iii) discussion of the key enablers for TinyAC implementation, and iv) highlighting the key challenges and future research directions.


\subsection{Article structure}
The rest of the paper is organised as follows. Section 2 introduces the fundamental concepts of AC, reviewing its evolution, core principles, and enabling architectures. Section 3 presents the notion of an \textit{Autonomic Computing Continuum} spanning end devices, edge, and clouds, highlighting the role and limitations of each layer. Section 4 introduces the proposed Tiny Autonomic Computing (TinyAC) paradigm, describing its decentralised MAPE-K–based architecture and key enablers. Sections 5, 6, and 7 examine these enablers in detail, focusing respectively on TinyML, agent observability, and multi-agent algorithms for resource-constrained environments. Section 8 discusses the other research challenges and section 9 concludes the paper by summarising the contributions and outlining perspectives for further work.

\section{Autonomic Computing}
AC derives its foundational inspiration from the human autonomic nervous system, which seamlessly manages complex bodily functions without conscious intervention and smoothly adapts to environmental changes \cite{self-adaptive_systems_review}. This paradigm aims to create computing systems that can manage themselves with minimal human intervention by embedding intelligent, self-managing capabilities into the infrastructure. AC was initially guided by four foundational properties known as \textit{self-CHOP} \cite{why_comp-based_should_be_autonomic} \cite{towards_ac_effective_event_management}: \textit{self-configuration}\cite{fuzzy_parametric_method_for_self_configuration}, \textit{self-healing}, \textit{self-optimisation}\cite{learning_deployment_trade-offs_for_self_optimization}, and \textit{self-protection}. Those properties are typically implemented via the widely adopted MAPE-K (Monitor-Analyse-Plan-Execute over Knowledge) feedback loop architecture. In addition to these, other \textit{self-*} terms also appeared in the literature, such as self-managing and self-awareness \cite{self_properties_for_ac}\cite{dissecting_self_properties}.

%
\begin{table*}[h!]
\setlength{\tabcolsep}{2pt}
\centering
\caption{Comparative analysis of Autonomic Computing survey papers}
\label{tab:survey_ac_comparison}
\resizebox{\textwidth}{!}{%
\begin{tabular}{lccc|ccc|ccccc|cccc|cc}

\multirow{2}{*}{\textbf{Survey Paper}} & \multicolumn{3}{c|}{\textbf{Main Focus / Domain}} & \multicolumn{3}{c|}{\textbf{IoT Architecture Layers}} & \multicolumn{5}{c|}{\textbf{Self-* Properties (CHOP)}} & \multicolumn{4}{c|}{\textbf{Methods \& Technologies}} & \multicolumn{2}{c|}{\textbf{System Type(Resources)}} \\ \cline{2-18} 

& \textbf{\begin{tabular}[c]{@{}c@{}}Foundational \\ Concepts\end{tabular}} & \textbf{Industrial} & \textbf{\begin{tabular}[c]{@{}c@{}}Framework / \\ Simulation\end{tabular}} & \textbf{\begin{tabular}[c]{@{}c@{}}Cloud / \\ Data Center\end{tabular}} & \textbf{\begin{tabular}[c]{@{}c@{}}Edge / \\ Fog\end{tabular}} & \textbf{\begin{tabular}[c]{@{}c@{}}End Device / \\ Sensor\end{tabular}} & \textbf{C} & \textbf{H} & \textbf{O} & \textbf{P} & \textbf{Others} & \textbf{\begin{tabular}[c]{@{}c@{}}AI \\ (ML/DL)\end{tabular}} & \textbf{\begin{tabular}[c]{@{}c@{}}Rule / Policy / \\ Agent-Based\end{tabular}} & \textbf{TinyML} & \textbf{\begin{tabular}[c]{@{}c@{}}Light \\ Algorithms\end{tabular}} & \textbf{Rich} & \textbf{Constrained} \\ 
\midrule
\textbf{Nami and Sharifi (2007)\cite{ac_a_new_approach}} & \checkmark &  &  & \checkmark &  &  & \checkmark & \checkmark & \checkmark & \checkmark & \checkmark &  & \checkmark &  &  & \checkmark & \\ 
\textbf{Nami and Bertels (2007)\cite{survey_ac_systems}} & \checkmark &  &  & \checkmark &  &  & \checkmark & \checkmark & \checkmark & \checkmark & \checkmark &  & \checkmark &  &  & \checkmark & \\ 
\textbf{Huebscher and McCann (2008)\cite{ac_degrees_models_applications}} & \checkmark & \checkmark & \checkmark & \checkmark & \checkmark & \checkmark & \checkmark & \checkmark & \checkmark & \checkmark &  & \checkmark & \checkmark &  &  & \checkmark & \\ 
\textbf{Klein et al. (2008)\cite{survey_context_adaptation_in_ac}} &  & \checkmark & \checkmark &  &  &  &  & \checkmark &  &  &  &  & \checkmark &  &  & \checkmark & \\ 
\textbf{Zhao et al. (2009)\cite{survey_on_ac_computing_research}} & \checkmark &  & \checkmark & \checkmark & \checkmark &  & \checkmark & \checkmark & \checkmark & \checkmark &  &  & \checkmark &  &  & \checkmark & \\ 
\textbf{Khalid et al. (2009)\cite{survey_of_frame_arch_techn_in_ac}} & \checkmark &  & \checkmark & \checkmark &  &  & \checkmark & \checkmark & \checkmark & \checkmark &  & \checkmark & \checkmark &  &  & \checkmark & \\ 
\textbf{Abeywickrama and Ovaska (2017)\cite{ac_methods_in_digital_service_ecosystem}} & \checkmark &  &  & \checkmark &  &  & \checkmark & \checkmark & \checkmark & \checkmark &  &  &  &  &  & \checkmark & \\ 
\textbf{De Azevedo and Ferraz (2022)\cite{survey_on_ac_multi_cloud}} & \checkmark &  &  & \checkmark &  &  & \checkmark & \checkmark & \checkmark & \checkmark & \checkmark & \checkmark & \checkmark &  &  & \checkmark & \\ 
\textbf{McLean and Sterritt (2023)\cite{ac_in_the_cloud}} &  & \checkmark &  & \checkmark &  &  & \checkmark & \checkmark & \checkmark & \checkmark &  & \checkmark &  &  &  & \checkmark & \\ 
\textbf{Ashraf et al. (2023)\cite{towards_autonomic_iot}} & \checkmark &  & \checkmark & \checkmark & \checkmark & \checkmark & \checkmark & \checkmark & \checkmark & \checkmark & \checkmark & \checkmark & \checkmark &  &  & \checkmark & \\ 
\textbf{Rouff and Tekeoglu (2024)\cite{sok_ac_based_methods}} &  & \checkmark & \checkmark & \checkmark & \checkmark &  & \checkmark & \checkmark & \checkmark & \checkmark &  &  &  &  &  & \checkmark & \\ 
\bottomrule
\end{tabular}%
}
\end{table*}

\begin{table*}[!ht]
\setlength{\tabcolsep}{4pt}
\centering
\caption{Evolution of Autonomic Computing}
\label{tab:ac_evolution}
\footnotesize
\begin{tabular}{p{0.1\textwidth}p{0.2\textwidth}p{0.3\textwidth}p{0.15\textwidth}p{0.15\textwidth}}
\toprule
\textbf{Era / Period} & \textbf{Characteristic Autonomic Systems} & \textbf{MAPE Loop Characteristics} & \textbf{ML / AI Techniques Used} & \textbf{Sophistication Level} \\
\midrule
2001–2004 \textit{(Static Policy-Based Era)} & Policy-driven systems introduced by IBM; autonomic managers follow if-then policies set by administrators. & \textbf{Monitor}: Simple sensors and threshold alerts. \textbf{Analyze}: Static rule evaluation. \textbf{Plan}: Predefined Event-Condition-Action (ECA) policies. \textbf{Execute}: Direct actuation via scripts. & No ML. Only deterministic logic and fixed rules. & \textbf{Static \& predefined} - no learning, no adaptation beyond hard-coded responses. \\
\midrule
2005–2008 \textit{(Early Learning Integration)} & Systems begin incorporating AI-inspired ideas (self-optimization, self-healing). Still rule-heavy but include probabilistic reasoning. & \textbf{Monitor}: Data collection with basic statistical triggers. \textbf{Analyze}:Bayesian inference, cost-sensitive classification for failure diagnosis. \textbf{Plan}:Reinforcement learning (RL) explored for policy learning, though limited by scalability. \textbf{Execute}: Non-adaptive. & Bayesian Networks, RL, basic classifiers (decision trees). & \textbf{Semi-dynamic} - learning offline or centrally; slow adaptation based on past experiences. \\
\midrule
2009–2014 \textit{(Model-Based and Predictive Autonomics)} & Self-adaptive systems start using predictive ML to improve decision-making. Runtime models and utility functions support adaptation. & \textbf{Monitor}: Predictive sensing, anomaly detection. \textbf{Analyze}: Supervised learning (SVMs, ANNs, regression) to predict QoS or failures. \textbf{Plan}: Genetic algorithms, heuristic search, early online RL for self-tuning. \textbf{Execute}: Feedback integrated to improve later analysis. & Decision trees, SVMs, ANN, regression, evolutionary optimization. & \textbf{Predictive} - learning used to forecast and optimize; models updated occasionally (offline retraining). \\
\midrule
2015–2018 \textit{(Adaptive \& Context-Aware Learning)} & Systems become context-aware and more autonomous. Learning adapts at runtime using real-time feedback loops. & \textbf{Monitor}: Statistical and unsupervised anomaly detection. \textbf{Analyze}: Deep and fuzzy neural networks for pattern recognition. \textbf{Plan}: Online RL and search-based optimization integrated with fuzzy logic. \textbf{Execute}: Begin incorporating safety checks and rollback. & Fuzzy NN, RNNs, online RL, hybrid AI-planning. & \textbf{Adaptive} - partial online learning; MAPE loop continuously refines policies. \\
\midrule
2019–2022 \textit{(Deep \& Reinforcement Learning Era)} & ML becomes central to AC design. Data-driven, continuous adaptation replaces rule-based logic. & \textbf{Monitor}: Streaming anomaly detection using unsupervised or deep models (autoencoders). \textbf{Analyze}: Deep neural networks (CNNs, LSTMs) for trend analysis. \textbf{Plan}:Deep Reinforcement Learning (DRL) for self-optimization and policy generation. \textbf{Execute}: Some self-checks use learned control logic. & CNNs, LSTMs, DRL, ensemble learning, hybrid planning. & \textbf{Continuous learning} - runtime models retrained using live data; systems adapt automatically. \\
\midrule
2023–2025 \textit{(On-Device and Federated Learning Era)} & Modern autonomic systems exploit on-device learning, federated ML, and edge autonomy. Systems train locally, share insights globally. & \textbf{Monitor}: Embedded ML agents perform on-device anomaly detection and context awareness. \textbf{Analyze}: Transformer-based models for log/event stream analysis; multimodal data fusion. \textbf{Plan}: Federated DRL enables coordination across distributed agents without central training. \textbf{Execute}: Closed-loop feedback for online fine-tuning of controllers (meta-learning). & Transformers, federated learning, online/meta-learning, multi-agent DRL. & \textbf{Self-evolving} - fully autonomous, continuously trained at runtime, adaptive to unseen contexts. \\
\bottomrule
\end{tabular}
\end{table*}

\subsection{Evolution of AC}
Research on autonomic computing has evolved since its introduction by IBM in the early 2000s \cite{the_vision_of_ac}. The evolution of autonomic computing research can be traced through a series of survey papers that demonstrate the field’s progression from its conceptual origins to current explorations across the cloud–edge–IoT continuum. Table~\ref{tab:survey_ac_comparison} summarises these studies, highlighting their primary focus, architectural scope, covered CHOP properties, methodological choices, and system constraints.

Initial works (\cite{survey_ac_systems} and \cite{ac_a_new_approach}) primarily focused on establishing the fundamental concepts and definitions of the field, meticulously detailing the motivations for AC by linking its roots to the growing difficulty of managing large-scale distributed systems. A central contribution of these papers was the explicit definition of the core \textit{self-CHOP} properties: \textit{self-configuration}, \textit{self-healing}, \textit{self-optimisation}, and \textit{self-protection}, as the cornerstones of any self-managing system. Furthermore, these works provided a blueprint for how such systems could be architecturally realised, offering detailed expositions of the Autonomic Element (AE) architecture and the central role of the MAPE-K feedback loop. In addition to these architectural models, the surveys helped structure the field by presenting key classification schemes, such as the five maturity levels of autonomy, which provide a roadmap for transitioning from manually managed to fully autonomic systems. The authors of \cite{survey_ac_systems} also noted that AC could become a key to achieving cost reductions in the management of complex IT infrastructure.

The work in \cite{ac_degrees_models_applications} stands out for the combination of historical context, practical examples, and forward-looking perspective. The paper describes influential pre-AC research, such as DARPA's Situational Awareness System (SAS). The authors also detailed some of the first concrete implementations of the MAPE-K loop by discussing specific toolkits, such as ABLE and Kinesthetics eXtreme. Notably, this work moved beyond simple rule-based approaches, explicitly mentioning the use of Machine Learning techniques, such as reinforcement learning, as a method for populating the \textit{Knowledge} component of the autonomic control loop. Most importantly, the paper extended the potential application of AC beyond traditional data centers. It described how autonomic principles could be applied across multiple layers of a system, including Wireless Sensor Networks and smaller sensors.

Building on the foundational understanding of AC, a series of surveys published in the late 2000s set out to systematically classify the field’s architectures and techniques from various perspectives. For example, the work in \cite{survey_context_adaptation_in_ac} adopted a requirements-driven perspective, first defining a set of specific requirements for autonomic systems, such as adaptability, awareness, and autonomy, and then using these criteria as a benchmark to evaluate and compare various architectural frameworks formally. In a complementary manner, shifting the focus from evaluation criteria to the core capabilities themselves, the survey \cite{survey_on_ac_computing_research} provided a practical exposition of the self-CHOP properties. This was achieved by illustrating each \textit{self} property with concrete application examples, thereby clarifying how abstract concepts like self-healing and self-optimisation were being implemented in early systems. Broadening this analysis, the authors of \cite{survey_of_frame_arch_techn_in_ac} presented a comprehensive survey of the diverse landscape of AC frameworks, categorising them based on their inspirational approaches, such as biologically-inspired, agent-based, or service-oriented, and meticulously detailing the specific techniques used to implement the various self-CHOP properties. Collectively, these papers provided a multifaceted view of the early AC landscape, offering researchers systematic ways to classify, evaluate, and understand the various approaches to building self-managing systems.

The survey \cite{ac_methods_in_digital_service_ecosystem} provides a comprehensive analysis of autonomic computing methods applied to Digital Service Ecosystems (DSEs) from a distinct service engineering perspective. The authors introduce a systematic comparison framework to methodically evaluate and contrast different approaches based on criteria relevant to requirements engineering and service architecture. This approach facilitates extensive comparisons, for instance, by analysing various autonomic computing methods within the context of DSEs and, conversely, evaluating existing DSE methods against the core principles of AC. This includes a detailed breakdown of their support for specific \textit{self} properties and essential quality attributes, such as evolvability and scalability. This work represents the field's maturation, moving beyond broad definitions to offer a structured, evaluative methodology for applying AC to a new class of complex, service-oriented systems.

Providing a targeted analysis of the contemporary multi-cloud environment, the research conducted in \cite{survey_on_ac_multi_cloud} explores the motivations for adopting AC in this context characterised by vendor heterogeneity and increased architectural complexity. The authors detail the specific autonomic characteristics required to manage multi-cloud systems, provide concrete examples of their implementation, and conclude by identifying the key limitations and ongoing challenges in the field. Taking a more comprehensive perspective, \cite{ac_in_the_cloud} also focuses on the cloud environment, highlighting the areas where AC has become essential, such as in Service Level Agreement (SLA) management and resource optimisation, while presenting a detailed overview of the current state-of-the-art. Furthermore, this work considers potential future trends that can shape the field, including advancements in security and energy-efficient computation. Together, these papers underscore the critical role of AC in modern cloud infrastructure, demonstrating its application in solving specific, contemporary challenges, such as multi-cloud management, and in shaping the future trajectory of the entire cloud computing paradigm.

The survey \cite{towards_autonomic_iot} represents one of the most comprehensive, multi-domain analyses of AC specifically within the context of the Internet of Things. After establishing a strong theoretical background, the paper outlines the goals of applying AC to IoT, where managing scale and heterogeneity with minimal human intervention is essential. {A key contribution of their work is restructuring the traditional self-CHOP taxonomy. Noting that IoT’s unique dynamics require a tailored approach, they merge self-healing and self-protection into a unified ‘self-security’ property and add self-organisation and self-adaptation to form a new five-property model.} Furthermore, the paper extensively details the key enabling technologies, such as AI/ML, Edge/Fog Computing, Blockchain, and SDN/NFV, and describes their critical roles at different layers and scopes within the IoT architecture. Positioning itself as a future-oriented reference, this work also provides an extensive review of upcoming challenges and research directions, making it a foundational work for understanding both the current state and future evolution of autonomic principles in the Internet of Things. {The paper hoevewer does not discuss the specific research challenges needed to developed true AC on the reseource-constrained devices}.

The survey \cite{sok_ac_based_methods} provides a highly specialised Systematisation of Knowledge (SoK) focused on the critical domain of Cyber-Physical Systems (CPS). The authors provide essential background on the Operational Technology (OT) landscape, defining and differentiating key systems, such as Industrial Control Systems (ICS), SCADA, and the Industrial Internet of Things (IIoT). They also show a detailed examination of how autonomic methods can be employed in these particular types of systems that are typically defined by real-time requirements and direct engagement with the physical environment. Moreover, this work puts a lot of focus on security, examining how Autonomic Computing, especially self-protection can be used to build inherently resilient, threat-aware industrial systems. This survey is therefore a key contribution to understanding the application of AC in mission-critical environments where security is not just a feature but a fundamental requirement.

% ...

\subsection{Autonomic Computing Evolution}
{Table~\ref{tab:ac_evolution} presents a chronological and technological evolution of AC, demonstrating its progression from centralised, static governance to decentralised, on-device intelligence. In the early iterations (2001–2008), AC relied heavily on fixed, administrator-defined policies and deterministic Event-Condition-Action (ECA) rules, offering limited adaptability. The intermediate years (2009–2022) witnessed a paradigm shift with the integration of machine learning, moving from predictive heuristics to deep reinforcement learning (DRL). This enabled systems to continuously learn and self-optimise. Most significantly, the current era (2023–present) represents a pivotal decentralisation of the MAPE-K loop. As indicated in the final row, the focus has shifted towards \textit{On-Device} and \textit{Federated Learning}, driven by the need to reduce latency and privacy risks. This historical progression provides the fundamental motivation for the proposed \textit{Tiny Autonomic Computing} architecture. While the industry trend points towards the edge, the application of complex autonomic logic on resource-constrained microcontroller units (MCUs used in the IoT end-devices) remains an emerging area that requires lightweight techniques discussed in the further sections of this work.}

\section{Autonomic Computing Continuum}
\label{AC_continuum}
The traditional view of AC is primarily focused on a single system or tightly coupled cluster. With the rise of cloud-native infrastructures, edge computing, and the Internet of Things (IoT), this perspective could be expanded into a continuum of autonomy, where self-management is applied across multiple layers of the system\cite{towards_enabling_autonomic_computing_in_iot_ecosystem}. Rather than a monolithic controller, autonomic responsibility might be delegated across cloud, edge, and end devices, each with distinct capabilities and constraints\cite{survey_autonomic_network_architectures}. This continuum ensures that different management tasks are performed at the most appropriate location, balancing computational complexity, latency requirements, and energy budgets\cite{survey_on_evaluating_quality_of_autonomic_iot_applications}.

The \textit{Autonomic Computing Continuum} considered in this work is illustrated in Figure~\ref{fig:New_IoT_AC}, which depicts the distribution of autonomic agents across the cloud, edge, and end-device layers. This continuum reflects a decentralised approach in which self-management capabilities are progressively adapted to the computational and energy constraints of each layer. While cloud environments support fully featured MAPE-K loops and global optimisation, edge nodes provide latency-aware, local autonomy\cite{adaptation_in_edge_computing}, and end devices operate lightweight autonomic agents tightly coupled with sensing and actuation. The heterogeneity of these layers is summarised in Table~\ref{table:layers_devices_comparison}, which compares representative devices in terms of memory capacity, computational power, energy efficiency, latency, and supported machine learning capabilities.

\subsection{Cloud}
At the top of the continuum, the cloud works as the global decision-making hub. It provides virtually unlimited computational and storage capacity, provisioned through clusters of virtual machines, containers, or specialised accelerators such as GPU and TPU farms. This makes it the obvious environment for carrying out the most demanding tasks of the autonomic loop, especially data analysis and the planning of suitable actions, where deep learning, predictive analytics, and optimisation algorithms can be executed at scale. The cloud is also ideal for long-term trend analysis or SLA monitoring\cite{autonomic_cloud_computing_research_perspective}. However, its primary limitation lies in latency, as the physical distance from end devices and reliance on network connectivity mean that it cannot guaranty real-time responses. Thus, although the cloud is well suited for strategic, large-scale optimisation\cite{ac_integration_with_multicore_systems}, latency-critical autonomic functions need to be moved closer to the edge.

\subsection{Edge (Fog)}
The edge, often referred to as the fog layer\cite{fog_computing_and_its_role_in_iot}, serves as the intermediary between the high-power cloud and the highly constrained IoT devices. Typical edge nodes include gateways, routers, micro data centers, and single board computers such as Raspberry Pi, BeagleBone, or NVIDIA Jetson, frequently running lightweight Linux distributions. These platforms are capable of running local autonomic managers, but implemented in a  simplified form\cite{ai_for_next_generation_computing}. Edge nodes perform aggregation, filtering, caching, and localised inference, therefore reducing both latency and bandwidth usage\cite{ai_augmented_edge_and_fog_computing}\cite{autonomic_computation_offloading_in_mobile_edge}. They can also support protocol translation, mobility awareness, and localised fault recovery, which makes them essential for domains such as vehicular systems or industrial automation. While more powerful than microcontrollers, edge devices face limitations in energy efficiency and cannot match the elastic scalability of the cloud \cite{adaptation_in_edge_computing}. Their role is therefore to provide mid-tier autonomy, responsive enough for real-time adaptation, but not as resource-rich as the cloud for global optimisation\cite{edge_mesh}.

\subsection{End devices}
The sensors as positioned at the outer edge of the continuum, actuators, and embedded IoT nodes that interact directly with the physical environment. These devices are typically powered by microcontrollers from manufacturers such as STMicroelectronics or Nordic Semiconductor, with only a few hundred kilobytes of RAM and limited flash memory. They can operate with highly constrained autonomy, often limited to collecting and monitoring data, and managing simple actuators, such as stepper motors and home lighting. Advances like TinyML and TensorFlow Lite Micro enable on-device inference of compact, pre-trained models\cite{self_powered_sensing_embedded_tinyml_for_anomaly_detection}.
In addition, these devices rely on wireless technologies such as Bluetooth Low Energy, Zigbee, LoRaWAN, or NB-IoT, where communication is often the dominant source of power drain. Security also presents a challenge: lightweight cryptography and anomaly detection\cite{iot_anomaly_detection_methods_and_applications} must be designed to protect devices that cannot support full security stacks\cite{basic_concepts_and_taxonomy_of_secure_computing}. Despite these limitations, end devices are vital for real-time sensing and actuation, providing the raw data and immediate responses that higher layers depend upon.

\begin{table*}[!ht]
\setlength{\tabcolsep}{4pt}
\centering
\caption{Comparison of representative devices across the Autonomic Computing continuum.}
\label{table:layers_devices_comparison}
\footnotesize
\begin{tabular}{p{0.15\textwidth}p{0.25\textwidth}p{0.25\textwidth}p{0.25\textwidth}}
\toprule
\textbf{Criterion} & \textbf{Cloud} & \textbf{Edge / Fog} & \textbf{End Devices} \\
\midrule
\textbf{Representative devices} & VMs, containers, GPU/TPU clusters & Routers, gateways (Raspberry Pi, BeagleBone, NVIDIA Jetson) & MCUs (STM32, Nordic nRF52, ESP32, Arduino) \\
\midrule
\textbf{Memory size} & RAM: 100s GB\newline Storage: TBs & RAM: $\sim$1--32 GB\newline Storage: $\sim$16--128 GB & RAM: $\sim$32--512 KB\newline Storage: $\sim$256 KB--4 MB \\
\midrule
\textbf{Compute power} & TFLOPs–PFLOPs & GFLOPs & MIPS (Million Instructions Per Second) \\
\midrule
\textbf{Power efficiency} & Energy-intensive; requires cooling & Moderate; balances power and performance & Ultra low-power; battery/energy harvesting \\
\midrule
\textbf{Latency} & High (\textgreater 10s ms); WAN dependent & Low ($\sim$10s ms) & Very low (\textless 10 ms) \\
\midrule
\textbf{Typical tasks} & Heavy ML/DL algorithms; global policy execution & Real-time inference, filtering, protocol translation & Sensing, actuation, simple anomaly detection \\
\midrule
\textbf{ML/DL capability} & Full-scale ML/DL; high level frameworks (TensorFlow, PyTorch) & Smart LLMs; optimized AI libraries (TensorFlow Lite, Edge Impuls) & TinyML, TensorFlow Lite Micro; no online training; limited RL \\
\midrule
\textbf{Communication} & WAN & Wi-Fi, Ethernet, 5G & BLE, Zigbee, LoRaWAN, NB-IoT \\
\midrule
\textbf{Autonomy support} & Full autonomy & Local autonomy with partial or reduced MAPE-K & Lightweight rule-based systems \\
\bottomrule
\end{tabular}
\end{table*}

\section{Tiny Autonomic Computing}
To effectively address the heterogeneity and resource constraints characteristic of the Internet of Things (IoT), we propose creating and deploying a dedicated, autonomous agent on every device within the computing continuum, from the edge layer to the cloud. {We call this novel approach \textit{Tiny Autonomic Computing (TinyAC)}. In this model, TinyML functions as the lightweight, embedded intelligence engine, effectively realising the functions of the MAPE-K control loop by interpreting local sensor data and system state in real-time.} This architecture is based on the well-established MAPE-K control loop, but, in sharp contrast to the traditional autonomic computing approach, which typically centralised the entire MAPE-K loop in a single, powerful entity, such as a central server, gateway, or router, our architecture is fundamentally decentralised. In the traditional paradigm, the central component maintains primary autonomy, performs all the heavy data processing and analysis, and then sends commands to lower-layer devices, often seen in early grid, cloud, or mobile application management systems.

Essentially, the implementation of the MAPE-K loop in our proposal is adaptive to the host's resources. End-devices, characterised by severe resource constraints, will operate a simplified and lightweight version of the agent with minimal processing requirements. This ensures that essential self-management functions, such as local self-configuration\cite{non_intrusive_contextual_dynamic_reconfiguration} or basic self-healing do not compromise the device’s core function or energy efficiency. In contrast, devices at the Edge/Fog and Cloud layers, possessing substantial computational capacity, will host fully functional MAPE-K agents\cite{modeling_analyzing_mape-k_for_self_adaptation} capable of executing more resource-intensive analysis algorithms (such as machine learning for predictive maintenance or global optimisation strategies).

\begin{figure*}[ht]
    \centering
    \includegraphics[scale=0.4]{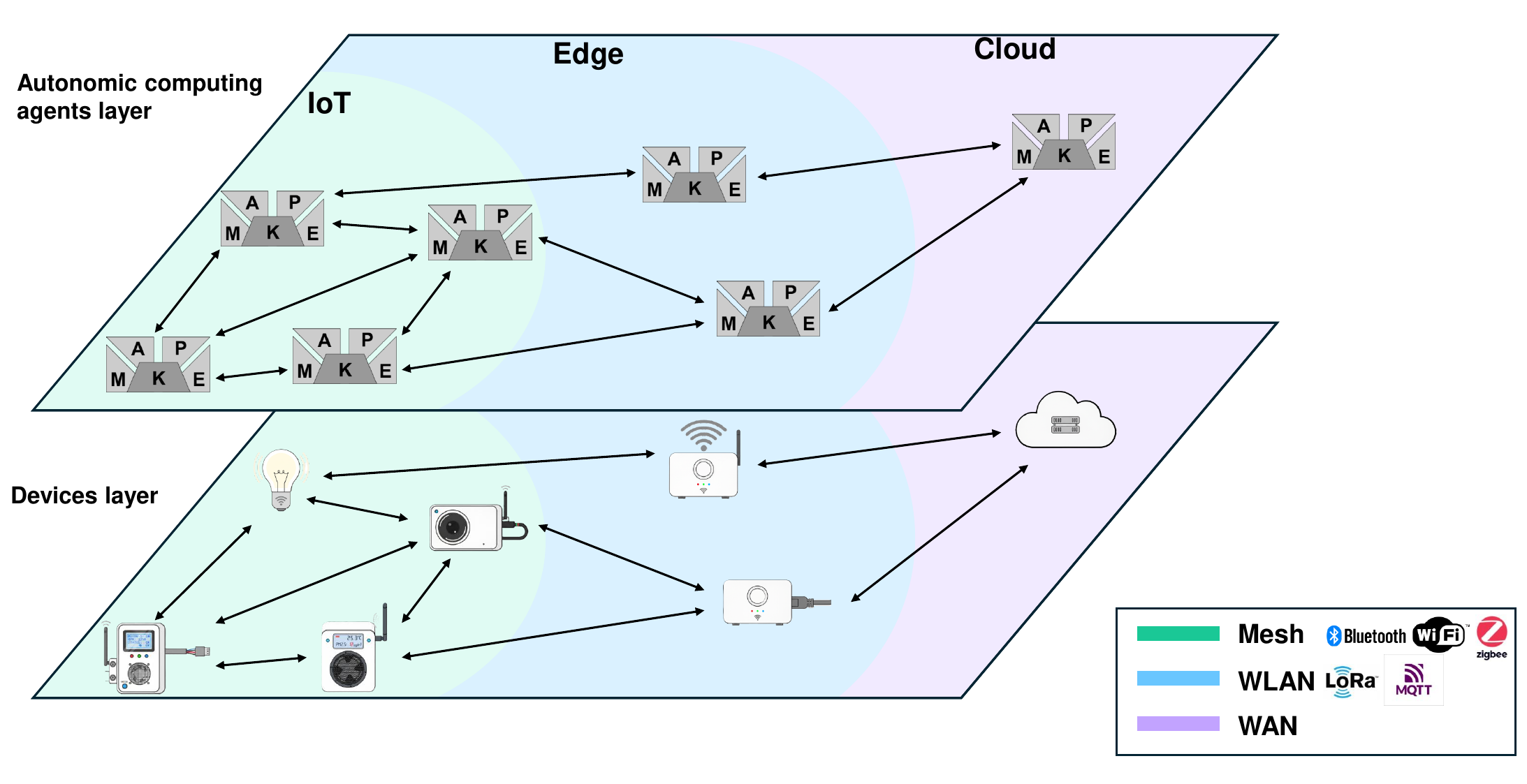}
    \caption{Autonomic Computing Continuum}
    \label{fig:New_IoT_AC}
\end{figure*}

Communication between the distributed agents depends on the host device's capabilities and location within the network hierarchy. {Figure \ref{fig:New_IoT_AC} illustrates the proposed architecture, which introduces an additional autonomic computing layer on top of the physical IoT infrastructure. The model is visualised as two parallel planes: (i) the bottom \textit{Devices layer}, comprising a heterogeneous mix of hardware from all tiers of the IoT topology, and the (ii) upper \textit{Autonomic computing agents layer}.} End-devices utilise established, energy-efficient IoT communication protocols, such as LoRa, MQTT, and Bluetooth, which are vital for battery longevity. In contrast, high-bandwidth nodes, such as gateways, routers, and cloud servers, are provisioned to utilise standard, high-throughput technologies, including Ethernet, to facilitate the efficient exchange of extensive telemetry and complex control policies necessary for network-wide autonomic governance. {The core novelty of this approach is the one-to-one mapping between these physical entities and the logical agents above. These agents do not operate in isolation, but as depicted by the directional links in the upper layer, they establish a collaborative overlay network, allowing them to communicate and coordinate self-management tasks across the entire system spectrum.} This layered, decentralised agent architecture provides the requisite flexibility to scale autonomic capabilities across the entire computing continuum while respecting the physical limitations of constrained IoT nodes\cite{deep_reinforcement_learning_for_autonomous_iot}.

\subsection{Use case}
To illustrate the practical application of Tiny Autonomic Computing, we consider a Wildfire and Illegal Presence Detection System deployed in a remote forest. Each node is a battery powered MCU with an additional energy source e.g. a small solar panel and is equipped with environmental sensors (temperature, humidity, smoke), a microphone, and a low-resolution camera, communicating via a low-bandwidth mesh network (e.g., LoRaWAN). In this scenario, the embedded TinyAC agent demonstrates the full spectrum of autonomic properties
\begin{itemize}
    \item \textbf{Self-Configuration}: Upon deployment, the agent identifies neighboring nodes to integrate itself into the mesh topology. Crucially, it autonomously negotiates the optimal RF transmission parameters, adjusting output power and modulation (e.g., Spreading Factor) to establish a reliable link without wasting energy on excessive signal strength.
    \item \textbf{Self-Optimization}: The agent continuously monitors its energy budget relative to the solar charging cycle (Knowledge). Under normal conditions, it utilizes a lightweight TinyML audio models to detect anomalies, keeping the power-hungry camera in deep sleep. If the battery level drops or solar input is low, the agent autonomously reduces its sampling frequency to prolong a battery lifetime through the night.
    \item \textbf{Self-Healing}: The agent actively maintains both its connectivity and its perception. If a neighbor node stops responding, it recalculates the routing path to bypass the dead node. Furthermore, if the primary audio model begins generating excessive false positives due to environmental noise (e.g., heavy rain), the agent detects this logical degradation and "heals" its perception by hot-swapping to a more noise-robust fallback model or switching its primary input to the smoke detector or short video verification.
    \item \textbf{Self-Protection}: To prevent battery exhaustion attacks (e.g., denial-of-sleep), the agent analyzes traffic patterns. If it detects an anomalous flood of wake-up packets, it interprets this as a security threat and temporarily shuts down its receiver, sacrificing connectivity to preserve its hardware lifespan.
\end{itemize}

It is important to note that several of the sophistication levels outlined in Table 2 may, in practical deployments, be partially realised through hardcoded logic within the application layer, particularly for static or semi-dynamic behaviours where deterministic policies remain sufficient. However, the TinyAC vision deliberately moves toward an orthogonal, autonomous management layer rather than embedding all intelligence directly into application-specific code. This separation promotes modularity, reuse, and system-wide self-management across the continuum. In particular, the most advanced sophistication levels, those involving continuous learning, runtime adaptation, and self-evolving behaviour, remain highly challenging given the resource constraints of MCU-based devices.

\subsection{Enablers for Tiny AC}
The rapid expansion of resource-constrained Internet of Things (IoT) devices, typically based on low-power microcontrollers, has introduced significant challenges related to system scalability, reliability, and lifecycle management. While AC provides a robust architectural paradigm for creating self-managing systems through its \textit{Monitor-Analyse-Plan-Execute-Knowledge (MAPE-K)} loop, its direct application on these embedded devices has been historically limited. The computational overhead of the traditional analysis and planning phases is often incompatible with the severe memory and processing constraints of microcontroller-based hardware. In parallel, the emergence of \textit{Tiny Machine Learning (TinyML)} has enabled a transformative shift, demonstrating the feasibility of running more complex machine learning models directly on the hardware at the extreme edge, providing on-device analytical capability.

Though these fields evolved independently, we argue that their integration is essential for genuine autonomy in constrained environments. This combination could drive a resource-aware autonomic decision-making process, allowing devices to transition from simple data reporting to true self-governanced autonomic devices. By fusing the analytical power of TinyML with the structured control framework of AC, a device can autonomously adapt its configuration, initiate self-healing actions to mitigate faults, and self-optimise critical resources, such as power consumption. The investigation of TinyAC is crucial for unlocking the full potential of large-scale IoT deployments, as it paves the way for systems that are inherently more resilient, efficient, and capable of operating with minimal human intervention on ubiquitous embedded hardware.

Realising the vision of fully autonomous, self-managing IoT systems requires a fundamental rethinking of how autonomic intelligence is embedded at the edge of the computing continuum. Resource-constrained devices cannot rely on constant connectivity to powerful cloud controllers, nor can they sustain heavyweight autonomic logic. In this context, the proposed \textit{enablers} represent the minimum technological foundation for transforming passive IoT nodes into active, self-governing entities:

\begin{itemize}
    \item (E1) \textit{TinyML} provides the means for devices to interpret their local environment and internal state, enabling situational awareness and timely adaptation directly at the point of sensing.
    \item (E2) \textit{Observability} ensures that this embedded autonomy remains transparent, accountable, and evolvable, allowing both local agents and higher-layer systems to understand behaviour, detect degradation, and guide long-term improvement. 
    \item (E3) \textit{Multi-agent algorithms} extend autonomy beyond individual devices, enabling collective intelligence, resilience, and coordinated adaptation across large-scale deployments. 
\end{itemize}

Together, these enablers shift the role of IoT devices from data producers to autonomous participants in a distributed autonomic ecosystem, laying the groundwork for scalable, resilient, and sustainable self-managing systems operating across the cloud–edge–device continuum.

\section{Tiny Machine Learning (E1)}
A recent advancement in embedded systems has enabled a fundamental shift in the design of intelligent systems, by moving some amount of computational resources and AI inference tasks from the powerful cloud\cite{cloud_computing_overview}\cite{connecting_fog_and_cloud_computing} and the fog/edge layers\cite{edge_computing_trends_challenges_directions}\cite{edge_computing_with_federated_tinyml} to the resource-constrained sensing layer. This approach, called TinyML, enables the execution of machine learning models on low-cost, low-power microcontrollers (MCUs) that are the core of most IoT end devices. Such on-device intelligence must address significant engineering challenges, including minimal memory footprints\cite{a_review_of_tinyml} often measured in kilobytes, rigorous low-power requirements\cite{energy_efficient_inference_for_uavs} dictated by battery operation\cite{simulating_battery_powered_tinyml_systems}, and communication heterogeneity of the IoT ecosystem. However, TinyML offers a range of significant advantages over traditional cloud-centric architectures. A primary benefit is enhanced data privacy by processing locally sensitive, raw sensor data, with only high-level insights or metadata being transmitted \cite{custom_tinyml_data_compression_for_iot}. This on-device processing directly implies a substantial reduction in bandwidth usage, which is a critical consideration for large-scale deployments.

Furthermore, TinyML drastically increases real-time responsiveness by eliminating the transmission latency to the cloud. The ability to perform analysis, filtering, and decision-making directly at the network edge is crucial for time-sensitive applications. Finally, it facilitates the creation of highly low-cost solutions, as it leverages ubiquitous and inexpensive MCUs. All of these things make TinyML an interesting and promising research direction poised to redefine the capabilities of intelligent and autonomous edge devices.

\subsection{TinyML - State of the art}
Tiny Machine Learning (TinyML) is a rapidly expanding field of research, and its growing importance is reflected in the increasing number of survey papers. These studies have aimed to define the landscape, classify its key elements, and outline the future direction of this emerging field. An analysis of this literature reveals a progression from broad architectural overviews to more specialised investigations of specific techniques and applications, which collectively set the stage for the next step in on-device intelligence.

Several comprehensive surveys have established a foundational overview of the TinyML ecosystem. The works of \cite{tinyml_for_ultra_low_power_ai}, \cite{tinyml_meets_iot_survey} and \cite{review_on_tinyml} provide broad introductions to the field, defining the TinyML paradigm and its relationship to the Internet of Things (IoT), and also try to provide the definition of TinyML. These papers meticulously outline the key benefits of TinyML, such as enhanced data privacy, reduced latency, and lower power consumption. They also summarise the core challenges, including severe hardware constraints and device heterogeneity. The authors of \cite{tinyml_for_ultra_low_power_ai} offer a systematic review with a particular focus on large-scale IoT deployments and the integration of TinyML with network technologies such as 5G and LPWAN. Providing a more practical, full-stack perspective, \cite{review_emerging_technology_of_tinyml} presents a detailed review of the enabling technologies, covering optimisation techniques, development boards, software frameworks, and educational resources. Similarly, the surveys by \cite{comprehensive_survey_on_tinyml}, \cite{tinyml_tools_appl_challenges_future_research}, and \cite{advancements_in_tinyml} offer extensive taxonomies of TinyML applications, categorising existing use cases across domains like healthcare, smart agriculture, and industrial monitoring. These works are invaluable for understanding the breadth of TinyML's impact and the general state-of-the-art.

These broad overviews are complemented by surveys that adopt a more specific technical approach. For example, \cite{ml_oriented_survey_on_tinyml} presents a distinctly machine learning-orientated perspective, analysing the nuances of different learning algorithms, model optimisation techniques, and the three primary development workflows (ML-oriented, hardware-oriented, and co-design). Similarly, \cite{from_tinyml_to_tinydl_survey} concentrates on the progression from TinyML to the more challenging Tiny Deep Learning (TinyDL). The authors present an in-depth analysis of the advanced compression methods and architectural innovations required to enable complex neural networks to run on microcontrollers. On the other hand, \cite{tinyml_progress_and_futures} emphasises the critical importance of system-algorithm co-design, introducing specific frameworks like MCUNet and detailing the progress from inference only models toward on-device training. From a systems perspective, the work by \cite{benchmarking_tinyml_systems} addresses the critical need for standardised evaluation by detailing the challenges and directions for benchmarking TinyML systems, leading to the creation of the MLPerf Tiny benchmark. Meanwhile, \cite{tinyml_enabled_frugal_smart_objects} analyse the topic from the viewpoint of \textit{frugal smart objects}, providing a practical survey of available frameworks and a real-world case study.

Most recently, research has begun to explore emerging directions beyond static, inference-only models. The survey \cite{reformable_tinyml} is a pivotal work in this area, as it is one of the first to systematically focus on \textit{Reformable TinyML}. This paper introduces a taxonomy for on-device learning, over-the-air (OTA) updates, and other methods that allow a model to be improved after deployment. This concept of reformability and post-deployment adaptation is a crucial prerequisite for achieving true self-management.

\subsection{Frameworks}
An analysis of TinyML frameworks and tools reveals a layered ecosystem with solutions offering a range of levels of abstraction, user expertise and hardware specificity. The foundational layer is formed by the core inference engines. TensorFlow Lite for Microcontrollers (TFLM)\footnote{https://www.tensorflow.org/lite/microcontrollers} is regarded as the prevailing open-source tool, offering a C++ interpreter that facilitates the execution of pre-trained models on bare-metal systems. A pioneering alternative to this approach is uTensor\footnote{https://utensor.github.io/website/}, which instead acts as a transpiler, converting TensorFlow models directly into self-contained C++ source code, though the more active TFLM community has largely superseded its development. TFLM's performance on ARM targets is significantly enhanced by ARM CMSIS-NN, a low-level library of optimised kernels that is not a framework itself, but rather a crucial acceleration component leveraged by TFLM and other frameworks.

Building upon this foundation, hardware vendors provide specialised tools such as STM32Cube.AI\footnote{https://www.st.com/en/embedded-software/x-cube-ai.html} and NXP eIQ\footnote{https://www.nxp.com/design/design-center/software/eiq-ai-development-environment:EIQ}. These tools, while similar in function to free model-optimisation and code-generation utilities, are designed to create a seamless yet proprietary development path, offering deep integration and performance profiling specifically for their respective MCU ecosystems. In stark contrast to these developer-centric tools, end-to-end MLOps platforms like Edge Impulse\footnote{https://edgeimpulse.com/}, Qeexo AutoML\footnote{https://qeexo.com/qeexo-automl/}, and Neuton.AI\footnote{https://www.nordicsemi.com/Products/Technologies/Edge-AI} offer a higher level of abstraction, often through graphical user interface (GUI)-based interfaces. While all three provide an end-to-end workflow from data to deployment, they have unique specialisations. Edge Impulse stands out as a general-purpose platform with custom NN EON Compiler
, Qeexo AutoML excels at handling sensor time-series data through its automated feature engineering, whileNeuton.AI provides service for training extremely compact neural networksfor the provided data. 

Serving a distinct but vital niche, lightweight transpilers like FogML\footnote{https://github.com/tszydlo/FogML}, emlearn\footnote{https://emlearn.readthedocs.io/en/latest/}, m2cgen\footnote{https://github.com/BayesWitnesses/m2cgen}, and sklearn-porter\footnote{https://github.com/nok/sklearn-porter} address the deployment of classical machine learning models (e.g., from scikit-learn), a domain largely untouched by the deep learning-focused frameworks. Finally, advanced compiler stacks like Apache TVM\footnote{https://tvm.apache.org/} (MicroTVM) represent a powerful, research-oriented alternative, using hardware-in-the-loop auto-tuning to generate highly optimised binaries that can outperform other runtimes. It is also essential to distinguish these MCU-focused tools from frameworks like ExecuTorch\footnote{https://docs.pytorch.org/executorch/stable/edge-platforms-section.html}, which target more powerful, operating-system-capable edge devices (SoCs) and are not suitable for the deeply constrained environment of microcontrollers. Collectively, this ecosystem offers a spectrum of options, ranging from low-level libraries that require deep expertise to fully automated platforms, enabling practitioners to select the tool that best matches their application needs, skill level, and hardware target.

\subsection{Gaps \& Research Challenges}

Despite significant progress in TinyML research, several fundamental gaps remain that limit its direct applicability as a core analytical component within TinyAC systems. Most current TinyML solutions are designed around static, inference-only models that are trained offline and deployed unchanged throughout the device's lifetime. While effective for well-defined and stationary tasks, this assumption conflicts with the dynamic nature of real-world IoT environments, where sensor characteristics, operational contexts, and environmental conditions evolve over time\cite{survey_methods_for_time_series_cpd}. As a result, ML model degradation due to concept drift, sensor aging, or deployment changes remains largely unaddressed at the microcontroller level \cite{evaluation_of_cpd_algorithms}.

A major research challenge lies in lightweight adaptation mechanisms that can operate within the severe memory, compute, and energy constraints of microcontroller-based devices. Existing approaches to online learning, reinforcement learning, or continual learning are typically designed for resource-rich edge or cloud environments and cannot be directly applied to TinyML platforms\cite{review_continual_lifelong_learning_with_neural_networks}. Future work must explore ultra-lightweight adaptation strategies, such as incremental parameter updates, hybrid rule–learning systems, or episodic retraining triggered by anomaly detection, while ensuring system stability and predictability.

On-device anomaly detection represents another critical gap. Although anomaly detection is frequently cited as a key TinyML use case\cite{unsupervised_tinyml_for_urban_noise_anomaly_detection}, many existing solutions rely on simplistic statistical thresholds or assume stable data distributions\cite{change_point_anomaly_detection_for_time_series_iot_data}. More robust approaches capable of distinguishing between benign environmental changes, sensor faults, and genuinely novel events are required. This challenge is closly tied to the need for efficient feature extraction, uncertainty estimation, and confidence-aware inference under tight resource budgets.

Furthermore, continual and lifelong learning remains largely unexplored in the context of TinyML. While recent works introduce mechanisms for post-deployment updates, such as over-the-air (OTA) model replacement\cite{ota_tinyml}\cite{tinyml_as_a_service} or limited on-device learning\cite{incremental_on_device_tinyml}\cite{tiny_fed_tl}, these techniques are not yet integrated. A key research direction is the development of TinyML models that can safely evolve over long operational lifetimes\cite{ml_mcu_framework}, guided by autonomic policies that balance learning benefits against energy consumption, memory usage, and operational risk \cite{202601.1931}.

Finally, there is a lack of co-design methodologies that jointly consider TinyML models, autonomic control logic, and hardware constraints. Most TinyML optimisation techniques focus narrowly on model size or inference latency, without accounting for their role within a broader self-manageability. Future research should adopt a holistic perspective, designing models, data pipelines, and adaptation mechanisms explicitly for autonomic behaviour, rather than treating TinyML as a standalone inference engine.

Addressing these gaps is essential for moving from isolated, intelligent IoT nodes toward truly autonomous, long-lived TinyAC agents capable of self-monitoring, self-adaptation, and sustained operation in dynamic environments.

\begin{table*}[!ht]
\setlength{\tabcolsep}{4pt}
\centering
\caption{Comparison of TinyML frameworks}
\label{tab:tinyML_frameworks_comparison}
\footnotesize
\begin{tabular}{p{0.13\textwidth}p{0.13\textwidth}p{0.06\textwidth}p{0.1\textwidth}p{0.05\textwidth}p{0.1\textwidth}p{0.08\textwidth}p{0.1\textwidth}p{0.09\textwidth}}
\toprule
\textbf{Framework / Tool} & \textbf{Development type} & \textbf{Interface} & \textbf{Cost} & \textbf{On-Device Learning} & \textbf{Algorithms} & \textbf{Development language} & \textbf{Output type} & \textbf{MCU / SoC} \\
\midrule
Edge Impulse & End-to-End & Web UI & Free use limited & No & DSP, ML, DL, Statistical & GUI / Coding & C++ Library, Binary & MCU \& SoC \\
\midrule
Neuton.AI & End-to-End & Web UI & Free use limited & No & DL (Proprietary NNs) & GUI & C Library & MCU \& SoC \\ \midrule
Qeexo AutoML & End-to-End & Web UI / PC App & Commercial & No & ML, DL, Statistical & GUI / Coding & Static C Library & MCU \& SoC \\
\midrule
TensorFlow Lite for Microcontrollers (TFLM) & Library & Coding & Open-Source & No & DL & C++ & C++ Library) & MCU \& SoC \\
\midrule
Apache TVM (MicroTVM) & ML Compiler Stack & Coding & Open-Source & No & DL & Python & Static C Library & MCU \& SoC \\
\midrule
ARM CMSIS-NN & Acceleration Library & Coding & Open-Source & No & DL (Kernels) & C/C++ & - & MCUs (ARM Cortex-M) \\
\midrule
STM32Cube AI & Hardware SDK & PC App & Free Commercial Tool & No & DL & GUI, CLI & C Library & MCU (STM32 only) \\
\midrule
NXP eIQ & Hardware SDK & PC App & Free Commercial Tool & No & DL & GUI, CLI & C/C++ code, Static C Library & MCU (NXP only) \\
\midrule
emlearn & Model Converter & Coding & Open-Source & No & ML & Python & C Code & MCU \& SoC \\
\midrule
m2cgen & Model Converter & Coding, CLI & Open-Source & No & ML & Python & Many languages & MCU \& SoC \\
\midrule
sklearn-porter & Model Converter & Coding, CLI & Open-Source & No & ML & Python & Many languages & MCU \& SoC \\
\midrule
ExecuTorch & Model Converter & Coding & Open-Source & No & DL & Python & PyTorch model file & SoC \\
\midrule
uTensor & Model Converter & Coding & Open-Source & No & DL & Python & C++ Code & MCU (ARM) \\
\midrule
FogML & Model Converter & Coding & Open-Source & Yes & ML & Python / C & C Code & MCU \\
\bottomrule
\end{tabular}
\end{table*}

%
\begin{table*}[h!]
\setlength{\tabcolsep}{2pt}
\centering
\caption{Comparative Analysis of TinyML Survey Papers}
\label{tab:survey_tinyML_comparison}
\resizebox{\textwidth}{!}{
\begin{tabular}{lccccccccccccccc}
\toprule
\multirow{2}{*}{\textbf{Survey Paper}} & \multirow{2}{*}{\textbf{Benchmark}} & \multirow{2}{*}{\textbf{Framework}} & \multirow{2}{*}{\textbf{Library}} & \multirow{2}{*}{\textbf{Use Case}} & \multirow{2}{*}{\textbf{Limitation}} & \multirow{2}{*}{\textbf{Enablers}} & \multirow{2}{*}{\textbf{Challenge}} & \multicolumn{6}{c|}{\textbf{Methods}} & \multicolumn{2}{c}{\textbf{Device}} \\ \cline{9-16}
&  &  &  &  &  &  &  & \textbf{DL} & \textbf{ML} & \textbf{\begin{tabular}[c]{@{}c@{}}Rule \\ System\end{tabular}} & \textbf{\begin{tabular}[c]{@{}c@{}}On-device \\ learning\end{tabular}} & \textbf{\begin{tabular}[c]{@{}c@{}}Autonomic \\ computing\end{tabular}} & \textbf{Other} & \textbf{MCU} & \textbf{SoC} \\ 
\midrule
\textbf{Ray\cite{review_on_tinyml}} & \checkmark & \checkmark & \checkmark & \checkmark & \checkmark & \checkmark & \checkmark & \checkmark & \checkmark &  & \checkmark &  &  & \checkmark & \checkmark \\ 
\textbf{Banbury et al.\cite{benchmarking_tinyml_systems}} & \checkmark &  &  & \checkmark & \checkmark &  & \checkmark & \checkmark & \checkmark &  &  &  &  & \checkmark & \checkmark \\ 
\textbf{Dutta \& Baharli\cite{tinyml_meets_iot_survey}} &  & \checkmark &  & \checkmark & \checkmark &  & \checkmark & \checkmark & \checkmark &  &  &  &  & \checkmark & \checkmark \\ 
\textbf{Sanchez-Iborra \& Skarmeta\cite{tinyml_enabled_frugal_smart_objects}} &  & \checkmark & \checkmark & \checkmark & \checkmark &  & \checkmark & \checkmark & \checkmark &  &  &  &  & \checkmark & \checkmark \\ 
\textbf{Abadade et al.\cite{comprehensive_survey_on_tinyml}} &  & \checkmark &  & \checkmark & \checkmark &  & \checkmark & \checkmark &  &  &  &  &  &  & \checkmark \\ 
\textbf{Schizas et al.\cite{tinyml_for_ultra_low_power_ai}} & \checkmark & \checkmark & \checkmark & \checkmark & \checkmark &  & \checkmark & \checkmark & \checkmark &  &  &  &  & \checkmark & \checkmark \\ 
\textbf{Rajapakse et al.\cite{reformable_tinyml}} & \checkmark & \checkmark &  & \checkmark & \checkmark &  & \checkmark & \checkmark & \checkmark & \checkmark & \checkmark &  &  & \checkmark & \checkmark \\ 
\textbf{Somvanshi et al.\cite{from_tinyml_to_tinydl_survey}} & \checkmark & \checkmark & \checkmark & \checkmark & \checkmark & \checkmark & \checkmark & \checkmark & \checkmark &  & \checkmark &  &  &  & \checkmark \\ 
\textbf{Lin et al.\cite{tinyml_progress_and_futures}} &  & \checkmark & \checkmark & \checkmark & \checkmark &  & \checkmark & \checkmark & \checkmark &  & \checkmark &  &  & \checkmark & \\ 
\textbf{Kallimani et al.\cite{tinyml_tools_appl_challenges_future_research}} & \checkmark & \checkmark & \checkmark & \checkmark & \checkmark & \checkmark & \checkmark & \checkmark & \checkmark &  & \checkmark &  & \checkmark & \checkmark & \checkmark \\ 
\textbf{Capogrosso et al.\cite{ml_oriented_survey_on_tinyml}} &  & \checkmark &  & \checkmark & \checkmark &  & \checkmark & \checkmark & \checkmark &  & \checkmark &  &  & \checkmark & \\ 
\textbf{Tsoukas et al.\cite{review_emerging_technology_of_tinyml}} &  & \checkmark & \checkmark & \checkmark & \checkmark & \checkmark & \checkmark & \checkmark & \checkmark &  & \checkmark & \checkmark &  & \checkmark & \checkmark \\ 
\textbf{Elhanashi et al.\cite{advancements_in_tinyml}} &  & \checkmark & \checkmark & \checkmark & \checkmark &  & \checkmark & \checkmark & \checkmark &  &  &  &  & \checkmark & \checkmark \\ 
\bottomrule
\end{tabular}
}
\end{table*}

\section{Observability (E2)}
IoT devices are increasingly deployed in dynamic, real-world environments, while the embedded logic, often powered by TinyML models, must continuously perform inference on streaming sensor data.  At the same time, the TinyAC agent should adapt to changes in environmental conditions, device placement, sensor degradation, and operational context. Standard performance metrics, such as aggregate accuracy or error rates, provide limited insight into why an agent's behaviour changes or which inputs or conditions are responsible for its behaviour. Furthermore, full data logging or centralised analysis is often infeasible in such systems due to bandwidth and storage limitations. As a result, practitioners cannot answer critical operational questions, including: (i) which input patterns produce extreme anomaly scores, (ii) how input feature distributions evolve over the time, (iii) whether observed anomalies stem from environmental change, sensor faults, or genuine novel events, and (iv) what aspects of the system should be reconfigured or retrained to maintain reliable operation.

Therefore, the observability is a fundamental enabler of TinyAC, as it should provide the necessary visibility into autonomous system behaviour, decisions made in the MAPE-K loop, and the knowledge gained across a highly decentralised and resource-constrained IoT continuum. This lack of observability creates a significant barrier to deploying robust, trustworthy TinyML solutions in long-running, safety-critical, or industrial applications, where understanding device behaviour is as important as device operability.

\subsection{Observability in Edge-Cloud Environments}
In Edge and Cloud environments, observability tooling ranges from open, vendor-neutral standards to fully integrated commercial platforms. Commercial platforms, including \textit{Datadog} and \textit{New Relic}, offer tightly integrated end-to-end solutions with advanced analytics and automation, but often assume persistent connectivity and higher resource availability, making them less flexible for decentralised edge deployments. In contrast, tools such as Prometheus\footnote{https://prometheus.io/} focus primarily on metrics collection and alerting and are well-suited for containerised cloud workloads but require complementary systems for tracing and log correlation.  

In this context, OpenTelemetry\footnote{https://opentelemetry.io/} provides a unified, backend-agnostic framework for collecting metrics, traces, and logs, enabling consistent observability across heterogeneous Edge and Cloud infrastructures while avoiding vendor lock-in. It is particularly well-suited for Edge/Cloud observability pipelines, as it decouples lightweight edge instrumentation from scalable analysis in the cloud, supporting heterogeneous, distributed systems with minimal architectural coupling. There is, however, limited support for lightweight IoT devices.

\subsection{Gaps \& Research Challenges}
In the context of TinyAC, observability must extend beyond conventional performance monitoring to encompass \textit{model-level}, \textit{data-level}, and \textit{environmental context}, while remaining compatible with the strong memory, energy, and bandwidth limitations of microcontroller-based devices\cite{mqtt_based_context_aware_autonomous_system_in_m2m}. 

Lightweight observability mechanisms should enable IoT devices to expose essential signals, such as input feature statistics, anomaly or confidence scores produced by TinyML models used by TinyAC agents, and indicators of sensor or data quality, without continuous transmission of the raw data\cite{iot_qwatch_framework_for_qos}. Edge and Cloud agents should be able to aggregate and correlate this information over time, constructing a global view of system state, data distribution shifts, and emerging failure patterns\cite{towards_interoperable_cognitive_and_autonomic_iot_systems}\cite{ride}. This hierarchical observability approach supports both temporal analysis of local events and cumulative analysis of long-term trends, enabling agents to identify the root causes of anomalies, distinguish between environmental change and device malfunction, and assess the impact of autonomic actions. 


\section{ Multi-Agent algorithms for TinyAC (E3)}
Multi-Agent Systems (MAS)\cite{introduction_to_m-a_systems} are used to solve complex problems by splitting tasks among many autonomous units. In the real world, these systems are essential for managing critical infrastructure where a single central controller, being a single point of failure, is too vulnerable. For instance,\cite{m-a_systems_and_applications} describes how multiple agents coordinate in smart grids to prevent power blackouts and manage energy efficiency in buildings. Other common applications listed by \cite{m-a_systems_survey} include traffic control, cloud computing resource management, and swarm robotics. Fundamentally, MAS represents a transition from handling all tasks within one centralised unit to relying on distributed intelligence. \cite{introduction_to_m-a_systems_chapter}. 

\subsection{Multi-Agent Systems in IoT}
Recent studies on Multi-Agent Systems (MAS) in the Internet of Things (IoT) context cover a broad spectrum of approaches to enhance autonomy, operational efficiency, and resource management. These studies often address the fundamental challenges of distributed systems, such as limited bandwidth, processing power, and battery life. A critical analysis of these works reveals a distinct spectrum regarding where the \textit{intelligence} is deployed.

\textit{Proxy Agents (Managed by Edge/Cloud).} In many existing solutions, the end-device (e.g., a sensor) acts as a passive terminal. The actual intelligent agent is a program running on a powerful server or gateway. \cite{energy_management_using_m-a_iot_ml} provides a clear example of this, where an Arduino-based device collects data, but the decision-making agent runs in the JADE (Java) framework on a separate computer. Similarly, \cite{m-a_systems_in_smart_manufacturing} demonstrates a smart manufacturing system where agents schedule production and detect faults. However, their implementation relies on Python-based simulations and MQTT brokers, indicating that the intelligence resides on a central controller or gateway rather than the constrained machine sensors themselves. \cite{cooperative_edge_caching_m-a_drl} follows this attitude by treating terminal devices as simple request generators. In their model, the intelligent agents are the Edge Servers that use Deep Reinforcement Learning (DRL) to decide what data to cache to reduce latency. This approach simplifies the device firmware but creates a dependency on constant connectivity.

\textit{Limited or Rule-Based Autonomy.} Some researchers propose that end-devices should have partial autonomy, but it is strictly limited to simple tasks to save energy and memory. \cite{improving_resource_allocation_in_iot_m-a} proposes a Hybrid Model. In this architecture, the end device has autonomy only through a simple IF-THEN rule. If the problem is too complex (requires learning), the decision is effectively offloaded to higher layers (Fog/Cloud). \cite{smart_house_ma_iot} describes household objects (e.g. lamps and TVs) as having embedded agents. However, they rely heavily on an IoT Gateway to standardise communication and connect to the network, implying the device's autonomy is limited to local, predefined behaviours using lightweight protocols such as UDP.

\textit{Full Embedded Autonomy} Only a few papers explicitly push for full autonomy directly on the end-device, which aligns closest with the concept of Tiny Autonomic Computing. \cite{embedded_ma_systems_home_energy} argues that nodes must be self-aware. They propose that the logic for calculating energy costs should run inside the appliance's firmware. This allows the device to autonomously \textit{sleep} or \textit{wake} based on local calculations, without waiting for a command from a cloud server. Furthermore, \cite{m-a_systems_autonomous_iot_network_management} discusses Distributed Reinforcement Learning, in which network nodes autonomously learn to prioritise tasks. While computationally demanding, this logic is fully decentralised, allowing peers to manage themselves rather than being managed by a central cloud.

Regardless of the level of autonomy, all these systems must exchange data. \cite{mas_in_iot_using_model_with_dsm} specifically argues against using Distributed Shared Memory (DSM) on microcontrollers, noting that these devices typically lack the required Memory Management Units (MMUs). This reinforces that message passing is the only viable communication strategy for constrained devices.

Recent studies highlight a divide in the level of autonomy of IoT end-devices. One approach, illustrated by \cite{energy_management_using_m-a_iot_ml} and \cite{cooperative_edge_caching_m-a_drl}, treats end-devices as passive sensors managed by intelligent agents residing on Edge or Cloud servers. This \textit{Proxy Agent} approach simplifies the device firmware but creates a dependency on constant connectivity. Conversely, \cite{embedded_ma_systems_home_energy} and \cite{improving_resource_allocation_in_iot_m-a} argue for \textit{Embedded Autonomy}, where decision-making logic (either rule-based or lightweight learning) resides directly on the microcontroller. This allows the device to function even when disconnected from the management layer, though it requires highly optimised protocols to fit within the device's constrained resources.

\subsection{Agent Interaction Protocols}
In the landscape of modern AI, several standardised protocols have emerged to help agents communicate. The Agent-to-Agent (A2A) Protocol \footnote{https://a2a-protocol.org/latest/} and IBM’s Bee Agent Framework (ACP), which currently is a part of A2A under Linux Foundation \footnote{https://github.com/i-am-bee/beeai-framework}, are designed for general-purpose collaboration. They allow agents to negotiate tasks using standard web technologies like HTTP and JSON. While excellent for cloud-based agents, they are considered \textit{heavy} because parsing text-based JSON messages consumes significant CPU resources.

Other protocols focus on security and decentralised identity. DIDComm ensures messages are secure and private using heavy encryption, while the Agent Network Protocol (ANP) and Fetch.ai’s uAgents focus on decentralised discovery and economic transactions between agents. These are highly applicable to web agents, but computations required by cryptographic algorithms could significantly increase the number of operations performed by a small device. Finally, the Model Context Protocol (MCP) by Anthropic is designed to connect Large Language Models (LLMs) to data tools.

The analysis of current standards shows a clear distinction: protocols like A2A, ACP, and DIDComm are optimised for resource-rich environments where memory and power are readily available. They rely on verbose formats like JSON or XML and complex encryption, which impose computational overhead. Consequently, there is a visible lack of standardised agent communication protocols suitable for the embedded market. For TinyAC, these cloud-based standards cannot be easily simplified, and a different approach is required.

A suitable protocol for Tiny AC Agents must fill the gap between high-level agent coordination and low-level embedded constraints. Firstly, it must be compatible with the constrained communication protocols listed in Table~\ref{table:iot_connectivity} and operate efficiently with limited payloads. Moreover, to minimise CPU usage, the protocol must be easy to parse, favouring simple serialisation over text processing. Finally, it must maximise the ratio of information gained to energy consumed. Every message sent should contain enough semantic context (internal state, peripheral and environmental conditions) to enable neighbours to reach decisions without additional queries. This ensures that, while the transmission frequency is reduced to save energy, the quality of cooperation remains high. The ideal protocol must achieve this while maintaining a minimal memory footprint and avoiding the large buffers required by modern web standards.
\subsection{Gaps \& Research Challenges}
Although the literature provides a rich resource of coordination strategies, most existing systems assume resources that are unavailable on a constrained microcontrollers. Cognitive models \cite{rational_com_in_m-a_environments} and deep learning mechanisms \cite{tarmac} require significant memory. Continuous consensus algorithms \cite{consensus_in_m-a_with_com_constraints} can quickly drain the power of small batteries. Even industrial platforms like VOLTTRON \cite{m-a_systems_and_applications} rely on Python, which is often too heavy for embedded hardware. Therefore, the TinyAC agent requires a specific dedicated solution.

A key research gap in TinyAC concerns how constrained agents exchange knowledge rather than raw data. Existing multi-agent solutions typically assume frequent message passing, verbose representations, or negotiation-based coordination, all of which are impractical on microcontrollers. TinyAC agents require compact, event-driven knowledge-exchange mechanisms that transmit only high-value information, such as anomaly flags, confidence scores, policy identifiers, or resource-state summaries \cite {it_measures_like_me}. Designing minimal, fixed-size knowledge messages that preserve semantic meaning while fitting within tight payload and energy budgets remains an open challenge. Additionally, there is no standard abstraction for cross-layer knowledge exchange, where end devices, edge nodes, and cloud agents maintain different internal representations. Lightweight, hierarchical knowledge summarisation rather than full state sharing appears essential but remains largely unexplored.

Equally challenging is maintaining agent knowledge over time under strict memory and computational constraints. Most existing belief-update, learning, or consensus algorithms assume unbounded state or continuous optimisation \cite{three_scenarios_for_continual_learning}, which are infeasible on MCUs. TinyAC agents require bounded-memory knowledge models, such as sliding-window statistics, compact belief tables, or approximate state machines, that support stable autonomic behaviour without continuous learning. Furthermore, long-lived deployments require explicit mechanisms for knowledge ageing and forgetting \cite {lifewatch}. Outdated knowledge must be discarded without losing rare but critical information. Developing predictable, energy-aware strategies for knowledge retention, decay, and consolidation—integrated directly into the MAPE-K loop remains a concrete and unresolved research problem for multi-agent TinyAC systems.

\begin{table*}[h!]
\setlength{\tabcolsep}{4pt}
\centering
\caption{Evolution of the wireless protocols in the IoT}
\label{table:iot_connectivity}
\footnotesize
\resizebox{\textwidth}{!}{
\begin{tabular}{>{\raggedright\arraybackslash}p{0.1\linewidth}>{\raggedright\arraybackslash}p{0.2\linewidth}>{\raggedright\arraybackslash}p{0.35\linewidth}>{\raggedright\arraybackslash}p{0.10\linewidth}>{\raggedright\arraybackslash}p{0.15\linewidth}}  
\toprule
Years & Technologies & Characteristics & Applications & Challenges \\  
\midrule
Early 2000s: Emergence of Basic Wireless Protocols & low-bandwidth protocols like Zigbee (IEEE 802.15.4), Bluetooth (classic), and proprietary RF solutions. & Limited range (10-100m); low data rates (e.g., Zigbee: \~250 kbps, Bluetooth: \~1 Mbps); moderately high power consumption partially suitable for battery-powered devices; external transceivers needed (high cost and complexity). & Basic home automation, industrial control, and wireless sensor networks. & Lack of standardization, limited interoperability, and bulky hardware
 integration. \\  
 \midrule
Mid-2000s to Early 2010s: Rise of Low-Power Wireless & Bluetooth Low Energy (BLE, 2010), improved Zigbee, and proprietary sub-GHz protocols. & Reduced power consumption (e.g., BLE) and enabled battery-powered devices; extended range (Sub-GHz $\sim$1km); integrated transceivers (reduced size and cost). & Wearables, health monitors, smart home devices, and early IoT deployments. & Limited data rates and scalability for dense networks; security concerns with early protocols. \\  
\midrule
Mid-2010s: IoT Boom and Protocol Diversification & Wi-Fi (low-power variants), Thread, Z-Wave, LoRaWAN, and NB-IoT emerged alongside BLE and Zigbee. & Higher data rates (Wi-Fi $\sim$150Mbps); LPWAN networks (LoRaWAN, NB-IoT with ranges $\sim$10 km); multi-protocol MCUs (e.g., supporting BLE + Zigbee + Thread); enhanced security (e.g., AES encryption, secure boot). & Smart cities, industrial IoT, agriculture, and connected consumer devices. & Balancing power, range, and data rate; complex protocol stacks required more MCU resources. \\  
\midrule
Late 2010s to Early 2020s: Integration and Standardization & Matter (2021), Bluetooth 5.x, Wi-Fi 6, and 5G-based IoT (e.g., Cat-M1). & Multi-protocol interoperability (Matter); improved protocols version (Bluetooth 5.x: increased range $\sim$1 km, improved speed $\sim$2 Mbps; WiFi 6: power-saving features); mesh networking; ultra-low-power MCUs with integrated transceivers; AI/ML capabilities integrated into MCUs. & Advanced IoT ecosystems, smart grids, asset tracking, and healthcare. & Increased complexity in firmware development and higher costs for advanced MCUs. \\  
\midrule
2020s and Beyond: Advanced Connectivity and Efficiency & Ultra-Wideband (UWB), 6G exploration, and enhanced 5G IoT. & Precise location tracking thanks to UWB (cm-level accuracy); multi-radio MCUs (e.g., BLE + Wi-Fi + LoRa); increased energy efficiency (near-zero standby power, wake-on-radio features); stronger security with hardware-based encryption; over-the-air (OTA) updates. & Autonomous systems, smart factories, AR/VR, and next-gen wearables. & Spectrum congestion, global supply chain issues, and balancing cost with advanced features. \\ 
\bottomrule
\end{tabular}
}
\end{table*}

\section{Research Challenges}


The research challenges associated with the key enablers of Tiny Autonomic Computing, i.e. TinyML, observability, and multi-agent coordination, have been extensively discussed in prior sections. Existing surveys and studies have already identified open problems related to lightweight learning, on-device adaptation, anomaly detection, communication efficiency, and decentralised coordination in resource-constrained environments. Collectively, these works provide a solid understanding of the algorithmic and architectural limitations faced by autonomous IoT systems at the microcontroller level. As such, the challenges related to the individual enablers themselves are not revisited in detail here.

Instead, this section focuses on a critical, largely underexplored obstacle that hinders progress in the field, such as the lack of dedicated tools, evaluation methodologies \cite {comparison_of_reinforcement_and_supervised_learning_methods}, and Autonomic Computing benchmarks for MCU-based IoT systems. While AC has benefited from well-established benchmarks and experimental platforms in cloud and edge environments, no equivalent ecosystem exists for validating autonomic behaviour on deeply constrained devices.

Current TinyML benchmarks, such as inference-centric microbenchmarks, primarily measure model accuracy, latency, memory footprint, and energy consumption in isolation. Although valuable, these metrics fail to capture the dynamic, closed-loop nature of autonomic systems. Key autonomic properties such as self-adaptation robustness, stability under environmental change, resilience to faults, policy convergence, and energy-aware decision-making, remain largely unmeasured. Without benchmarks that reflect these dimensions, it is impossible to objectively compare TinyAC approaches or assess their real-world viability.

Furthermore, the absence of tooling support for autonomic experimentation on microcontrollers significantly limits reproducibility and adoption. Existing development environments are optimised either for TinyML inference or for embedded firmware development, but not for experimenting with MAPE-K loops, policy evolution, or distributed autonomic coordination. Researchers often resort to ad hoc implementations, custom instrumentation, and non-standard evaluation setups, making cross-study comparison difficult and slowing scientific progress.

A pressing research challenge is therefore the design of standardised TinyAC benchmarks that integrate sensing, inference, decision-making, actuation, and communication within realistic MCU constraints. Such benchmarks should include repeatable workloads, fault injection scenarios, energy and latency measurements, and well-defined success criteria for autonomic behaviour. Equally important is the development of lightweight tooling that supports the experimentation, monitoring, and evaluation of autonomic control loops on real hardware, rather than relying solely on simulation or proxy agents at the edge or in the cloud.

Addressing this tooling and benchmarking gap is essential for advancing Tiny Autonomic Computing from a conceptual paradigm to a mature engineering discipline. Without shared evaluation frameworks and reference implementations, progress will remain fragmented, and the true potential of autonomic intelligence at the extreme edge will remain difficult to quantify and validate.

\section{Summary and conclusions}
This paper examines the intersection of \textit{Autonomic Computing} and \textit{TinyML}, arguing that autonomic principles must be extended beyond cloud and edge environments to include resource-constrained IoT end devices. We have identified research on \textit{Tiny Autonomic Computing (TinyAC)} as a decentralised, lightweight realisation of the MAPE-K paradigm tailored to microcontroller-based systems.

The discussed \textit{Autonomic Computing Continuum} highlights how autonomic responsibilities can be distributed across the cloud, edge, and device layers based on their capabilities. Within this continuum, TinyAC enables local autonomy, improved responsiveness, and reduced dependency on continuous connectivity. The paper identified TinyML, observability, and multi-agent coordination as the key enablers for achieving such autonomy and discussed their roles in supporting self-managing behaviour under strict resource constraints.

While many algorithmic challenges related to these enablers have been addressed in prior work, this paper emphasised a critical gap in the availability of tools, evaluation methodologies, and benchmarks for autonomic behaviour on MCU-based IoT platforms. Addressing this gap is essential to advancing TinyAC from a conceptual framework to a mature, reproducible engineering discipline. Overall, TinyAC represents a promising direction toward scalable and resilient autonomous IoT systems operating across the computing continuum.

\section*{Acknowledgements}
TBD in the camera ready version.

\bibliographystyle{ieeetr} 
\bibliography{references}






\end{document}